# Do Large Return Movements Strengthen Global Equity Connectedness? Evidence from Developed Markets and India

Ajay Chauhan[1], Priya Gupta[2], Ishank Mishra[3], Harshita Sharma[4], Anirban Chakraborti[5], Sanjeev Gupta[6]

[1]BIM-Trichy, Tamil Nadu, India
[2,4]Atal Bihari Vajpayee School of Management and Entrepreneurship, Jawaharlal Nehru University, Delhi, India
[3]Stony Brook University, New York, USA
[5]School of Computational and Integrated Sciences, Jawaharlal Nehru University, Delhi, India
[6]Department of Management Studies, Indian Institute of Technology (Indian School of Mines), Dhanbad, Jharkhand 826004, India

ajay@bim.edu, priyagupta@jnu.ac.in, ishank.mishra@stonybrook.edu, harshi60_sme@jnu.ac.in, anirban@jnu.ac.in, 26DP0057@iitism.ac.in

*Corresponding author:* priyagupta@jnu.ac.in

## Abstract

In an increasingly multipolar financial system, extreme market shocks propagate across borders not only through asset prices, but also through asymmetric and tail-risk channels. This study analyzes contagion mechanisms across six stock exchanges, namely Nifty 50 (India), S&P 500 (USA), DAX (Germany), FTSE 100 (UK), Nikkei 225 (Japan), and Hang Seng (Hong Kong), to identify which markets generate risk and which absorb it. Daily data spanning from 31 March 2015 to 30 June 2026 are used in the study to evaluate spillovers among absolute returns, squared returns, cubic absolute returns, and fourth-power returns using a vector autoregression-based connectedness approach, with the stationarity of the time series verified using the Augmented Dickey-Fuller test. The overall spillover is quite small in case of absolute returns (34.45%). Nonetheless, it continues to be fairly stable at 49–52% in case of square, cube, and fourth power return transformation, suggesting greater connectedness in the case of transformations where bigger return movements matter. The DAX and FTSE 100 are the leading net transmitters of risk, the Nifty 50, Nikkei 225, and Hang Seng are net absorbers, and the S&P 500 lies in between. The results provide important lessons for portfolio diversification, risk management, and cross-border regulation in an increasingly multipolar financial world, and represent an innovation in connectedness analysis by comparing spillovers across different return-magnitude transformations.

## 1. Introduction

The financial markets of the entire globe have become highly integrated over the last three decades due to factors such as capital account liberalization, the growing trend of cross-border institutional investing, and financial innovations. Although financial integration provides several benefits such as efficient capital allocation and diversification, the downside is the greater speed and magnitude of economic shocks transmitted across borders. These financial shocks were witnessed in events such as the 1997 Asian financial crisis, the 2008 global financial crisis, the European sovereign debt crisis of 2010–2012, the market collapse during the 2020 global COVID-19 pandemic, and finally the turmoil during the period of 2025–2026 with respect to an AI-driven equity rally followed by the correction in the technology sector. Hence, financial contagion has become an important phenomenon. Network-based studies treat such systemic risk as an emergent property of interconnected markets and institutions [1]. The academic definition of contagion has largely centered on the transmission of mean returns and volatility. Forbes and Rigobon [2] showed that contagion differed from mere interdependence because it entailed an increase in cross-market correlation beyond that attributable to common global shocks. Diebold and Yilmaz [3–5] later introduced a methodology for quantifying return and volatility spillovers based on variance decomposition analysis of vector autoregressive (VAR) models, which provided a wide range of tools for assessing directional contagion. The connectedness index suggested by these authors has developed into a widely used standard in empirical finance. Yet, growing evidence suggests that the mean-and-variance approach does not fully capture the distribution of financial shocks. Asset returns are known to have fat tails, asymmetric distributions, and time-varying skewness and kurtosis [6,7]. In times of market distress, the distribution of returns tends to be more negatively skewed and leptokurtic. This implies that losses the Gaussian framework predicts. If cross-market spillovers also reflect asymmetric return movements and extreme market fluctuations, conventional connectedness measures based solely on returns and volatility may fail to capture the full extent of financial interdependence.

Against this backdrop, the current study investigates spillover connectedness of six main equity markets, namely Nifty 50 (India), S&P 500 (USA), DAX (Germany), FTSE 100 (UK), Nikkei 225 (Japan), and Hang Seng (Hong Kong) over the period 31 March 2015 – 30 June 2026, where the sample includes the COVID-19 crash in 2020 and also the AI-driven stock market rally and correction in the technology sector in 2025-2026. Unlike studies which focused solely on returns or volatility, the current study utilizes the Diebold-Yilmaz connectedness approach on four types of return transformations, namely absolute returns ($|r|$), squared returns ($r^2$), cubic absolute returns ($|r|^3$), and fourth power returns ($r^4$), each putting more emphasis on larger movements in returns. Two main questions will be asked in this study. Does the level of connectedness differ when more emphasis is put on large returns? And is the hierarchy of net transmitters and net receivers stable for the four transformations?

The study contributes to the literature in four ways. First, it expands the Diebold-Yilmaz approach [3-5] to cover more than return and volatility spillovers, which have been the focus of research thus far by estimating connectedness among four return magnitude transformations in a unified approach covering leading developed economies and an important emerging economy. Second, it finds that overall connectedness increases from 34.45% for absolute returns to approximately 49-52% for squared, cubed, and fourth power absolute returns, implying that risk measurement approaches based on returns and volatilities only underestimate cross-market connectedness during times of large returns. Third, it examines whether the relative roles of individual markets are consistent across transformations: FTSE 100 and DAX continue to be net transmitters, with net transmitter roles becoming stronger under higher power transformations, while S&P 500 switches from being a net transmitter for absolute returns to being close to being neutral. Fourth, it sheds light on the role of India in global connectedness. In all transformations considered, the Nifty 50 qualifies as the net receiver, and it is also the largest net receiver for the cubic absolute and fourth-power transformations of the returns, an observation that bears directly on regulators in developing markets and portfolio managers as Asia’s representation in world portfolios increases. Because the six markets close at different times of the trading day, these directional results are interpreted as predictive connectedness rather than causal transmission, and their robustness is examined using alternative lag lengths, forecast horizons, and weekly data.

The rest of the paper is organized as follows. Section 2 presents the literature review on financial contagion, spillover models, and spillover analysis across return-magnitude transformations. Section 3 provides information about the dataset used and explains the VAR-based connectedness approach applied to four return-magnitude transformations. Section 4 presents and discusses the empirical results, including descriptive statistics, unit root tests, and spillover estimates across four return-magnitude transformations. Section 5 deals with the implications of our results and their place in the financial contagion and systemic risk literature. Section 6 concludes the paper.

## 2. Review of Literature

### 2.1 Financial Contagion: Concepts and Measurement

Since the 1990s, the theoretical and empirical investigation of financial contagion has come a long way. Evidence of excess co-movements in equity markets during crises was provided by King and Wadhwani [8], who attributed it to rational information transmission. Forbes and Rigobon [2] made a methodological contribution, showing that the rise in cross-market correlations observed in times of turmoil is partly attributable to high volatility biasing the estimates, and, after correction, found little evidence of pure contagion during the 1997 Asian crisis. However, this result was later contested by Corsetti, Pericoli and Sbracia [9], who argued that tests robust to heteroskedasticity indicate significant changes in cross-market correlation during turbulence. In addition, Bekaert and Harvey [10] decomposed emerging-market equity co-movements into a global, regional, and idiosyncratic component, finding that the global component had grown significantly during the late 1990s. Longstaff [11] applied this methodology to credit markets and showed that the contagion during the 2007–2008 subprime crisis was driven mainly through investors’ portfolios and liquidity. Dungey et al. [12] more recently developed a factor model that can simultaneously detect hidden contagion factors across equities, bonds, and foreign exchange markets, and concluded that contagion is widespread and multi-channel. Network approaches complement these correlation-based tests: linking stock-index networks to trade and FDI networks across countries shows that greater trade connectivity goes with higher cross-market return correlations [13,14].

## 2.2 Spillover Frameworks and Connectedness

The first spillover index, formally proposed using forecast-error variance decompositions in a VAR model, was presented by Diebold and Yilmaz [3]. This development enabled the directional measurement of return spillovers across financial markets. Subsequent developments of this spillover index [4,5] used generalized variance decompositions, which were order-invariant, thereby enabling the distinction between gross and net spillovers. With such developments, the connectedness index has since been widely used in empirical studies that focus on measuring financial contagion. Studies on spillovers in commodity markets [15], exchange rates [16], cryptocurrency markets [17], and real estate markets [18] have since emerged. Spillover decomposition in frequency bands was recently developed by Baruník and Křehlík [19]. Previous research utilizing a time-varying-parameter VAR (TVP-VAR) approach to evaluate how connectedness evolves over time indicates that spillovers intensify markedly during economic downturns and crisis episodes [20]. Zhang et al. [21] employed the connectedness approach during the coronavirus pandemic, identifying a sudden increase in spillovers that was much faster than the increase observed during the 2008 global recession. Rai et al. [22] similarly documented significant volatility contagion among major financial markets during the COVID-19 pandemic. Connectedness also shapes how shocks spread through real-economy networks: on India’s firm-level production network, ‘too-big-to-fail’ modules matter more for distress propagation than ‘too-central-to-fail’ ones [23].

## 2.3 Skewness, Kurtosis and Extreme Returns in Finance

It has been known since the early results of Mandelbrot [24] about the fat tails and scaling nature of commodity price changes that the mean-variance framework fails to fully capture the distributional features of financial returns. These stylized facts of financial returns, including fat tails and volatility clustering, are reviewed comprehensively in [25]. Co-skewness has been identified by Harvey and Siddique [7] as a priced risk factor in stock markets, yielding a positive risk premium in asset-pricing models that extend the CAPM to account for skewness. Kraus and Litzenberger [26] were among the first researchers to establish a model for pricing systematic skewness, where investors are willing to be compensated for holding stocks that exhibit negative co-skewness with the market portfolio. Jondeau and Rockinger [27] estimated conditional models for skewness and kurtosis using the Hansen [28] skew-t distribution and found that both are highly time-varying and regime-dependent. Amaya et al. [29] computed realized skewness and kurtosis from high-frequency intraday data and demonstrated their predictive power for equity returns, while Patton and Sheppard [30] used realized semi-variances and signed jumps to show that negative jumps drive future volatility persistence. The above results have also been validated for various types of assets, among them currency [31] and fixed-income assets [32]. Recent studies have extended the Diebold–Yilmaz connectedness framework beyond first and second moments to examine spillovers in higher-order moments and tail risks across equity and commodity markets [33–35]. For instance, Bouri et al. [33] and Nekhili and Bouri [35] examined higher-order moment and co-moment spillovers across US equity, crude oil, and gold markets, while Nekhili et al. [34] analyzed higher-order moment connectedness across European stock sectors, showing that tail- and higher-moment connectedness behaves differently from conventional volatility spillovers and provides distinct signals for portfolio risk management.

### 2.4 The Role of Asian Markets in Global Risk Transmission

Concurrently with the rise in Asia's economic significance, its influence on international financial markets has expanded. According to Ng [36] and In et al. [37], spillovers have occurred from the Japanese and Hong Kong markets to other Asian and international indices after the outbreak of the financial crisis in 1997. Zhou et al. [38] showed that the Chinese stock markets had become a net transmitter of volatility to several advanced markets by the mid-2000s, and many subsequent studies have argued that Asian markets’ influence on international financial markets has shifted from being mainly receivers of shocks to transmitters of shocks. In light of the recent pandemic, Contessi and De Pace [39] found that the Chinese market experienced sudden, early collapses, triggering the direct transmission of statistical instability to all other major global economies.

There is greater uncertainty about whether such a crisis-related order extends over a longer period, including both periods of crisis and peace. In Sect. 5.5, we will return to this issue in view of the results of our current study, which indicate a completely different order of transmitters and receivers for the period 2015–2026.

### 2.5 Research Gap and Contribution

Existing connectedness studies focus mainly on return and volatility spillovers, with limited attention to how spillovers change as greater weight is placed on large return movements in a panel that combines advanced markets with the Nifty 50. This paper addresses this gap by conducting a unified empirical study of spillover connectedness across four return-magnitude transformations on six global stock markets. By comparing the magnitude and direction of spillovers across these transformations, the study examines whether the relative positions of individual markets as net transmitters or receivers remain consistent or vary with the magnitude of return movements.

## 3. Research Methodology

### 3.1 Data

Daily closing price data of the indices Nifty 50 (India), S&P 500 (US), DAX (Germany), FTSE 100 (UK), Nikkei 225 (Japan) and Hang Seng (Hong Kong) are used as market indicators in this paper. The period of sampling is chosen considering the required time frame, from 31 March 2015 to 30 June 2026. By doing previous close alignment of trading days, 2,934 daily price data per market is obtained and thus, $T=2,933$ daily logarithmic returns. The time series data contain several periods of market volatility, including the collapse during the COVID-19 crisis in 2020, the recovery, the AI-driven rally of 2025–2026, and the technology crash. The data were obtained through the finance library in Python with tickers ^NSEI (Nifty 50), ^GSPC (S&P 500), ^GDAXI (DAX), ^FTSE (FTSE 100), ^N225 (Nikkei 225), and ^HSI (Hang Seng). Logarithmic returns are calculated as $r_t = 100 \times [\ln(P_t) - \ln(P_{t-1})]$, where $P_t$ is the price on day t. The return series are expressed as percentages. Those days where none of the six markets traded are excluded, and non-trading days specific to an individual market are filled with the previous close.

### 3.2 Descriptive Statistics and Stationarity Testing

Prior to estimating the spillover model, the distributional properties of each return series are characterized through standard descriptive statistics, including the mean, standard deviation, minimum, maximum, skewness, and excess kurtosis. The augmented Dickey–Fuller (ADF) test is applied to both the level and return series to verify the order of integration. Level series are expected to follow an I(1) process, while return series should be I(0). Only stationary series are included in the VAR framework to ensure consistent estimation.

The ADF regression for a series $y_t$ is specified as:

$$\Delta y_t = \alpha + \gamma y_{t-1} + \sum_{j=1}^{q} \delta_j \Delta y_{t-j} + u_t \tag{1}$$

where $\Delta$ is the first difference operator, $\alpha$ is a constant, $q$ is the number of augmenting lags, and $u_t$ is a white noise disturbance. The null hypothesis of a unit root, $H_0$: $\gamma = 0$, is tested against the stationarity alternative $H_1$: $\gamma < 0$. The normality of each return series is tested with the Jarque-Bera statistic:

$$JB = \frac{T}{6}\left[S^2 + \frac{K^2}{4}\right] \tag{2}$$

where $T$ is the number of observations, $S$ is the sample skewness, and $K$ is the sample excess kurtosis. Under the null hypothesis of normality, JB follows a chi-square distribution with two degrees of freedom.

### 3.3 Vector Autoregressive Framework

Following Diebold and Yilmaz [4,5], the spillover analysis is conducted within a VAR(p) framework. Let $X_t = (x_{1t}, x_{2t}, \ldots, x_{nt})'$ be an $n \times 1$ vector of transformed return series at time $t$. The VAR(p) model is specified as:

$$X_t = \sum_{i=1}^{p} \Phi_i X_{t-i} + \varepsilon_t \tag{3}$$

where $\Phi_i$ are $n \times n$ coefficient matrices and $\varepsilon_t \sim (0, \Sigma)$ is a vector of disturbances. Lag length $p$ is selected using the Akaike Information Criterion (AIC). The generalized forecast-error variance decomposition (GFEVD), proposed by Pesaran and Shin [33][40], is then used to decompose the H-step-ahead forecast-error variance of each variable into contributions from shocks to that variable in the system. Unlike Cholesky decompositions, GFEVD is invariant to the ordering of variables.

The VAR(p) in Eq. (3) admits the moving average representation:

$$X_t = \sum_{h=0}^{\infty} A_h \varepsilon_{t-h} \tag{4}$$

where the $n \times n$ coefficient matrices are obtained recursively as:

$$A_h = \sum_{i=1}^{p} \Phi_i A_{h-i}, \quad A_0 = I_n, \quad A_h = 0 \ \ for \ \ h < 0 \tag{5}$$

The H-step-ahead GFEVD measures the share of the H-step-ahead forecast error variance of market $i$ that is attributable to shocks in market $j$:

$$\theta_{ij}(H) = \frac{{\sigma_{jj}}^{-1} \sum_{h=0}^{H-1} \left(e'_i A_h \Sigma e_j\right)^2}{\sum_{h=0}^{H-1} \left(e'_i A_h \Sigma A'_h e_i\right)} \tag{6}$$

where $\Sigma$ is the covariance matrix of $\varepsilon_t$, $\sigma_{jj}$ is its $j$ th diagonal element, and $e_i$ is an $n \times 1$ selection vector with unity in the $i$ th position and zeros elsewhere. Because the generalized shocks are not orthogonalized, the elements of each row of $\theta(H)$ do not sum to one. Each element is therefore normalized as:

$$\tilde{\theta}_{ij}(H) = \frac{\theta_{ij}(H)}{\sum_{j=1}^{n} \theta_{ij}(H)} \tag{7}$$

so that $\sum_{j=1}^{n} \tilde{\theta}_{ij}(H) = 1$ for every market $i$ and $\sum_{i=1}^{n} \sum_{j=1}^{n} \tilde{\theta}_{ij}(H) = n$.

### 3.4 Spillover Analysis across Return Magnitude Transformations

The present study applies the VAR-based spillover framework to four transformations of daily log-returns that place different weights on return magnitudes:

- First-order transformation ($|r|$): absolute returns, representing the magnitude of return movements.
- Second-order transformation ($r^2$): squared returns, which place greater weight on larger return movements and are commonly used as a volatility proxy.
- Third-order transformation ($|r|^3$): cubic absolute returns, which place greater weight on large return movements than squared returns.

- Fourth-order transformation ($r^4$): fourth power returns, which place the greatest weight on extreme return movements among the four transformations.

Formally, the transformed series for market i is defined as:

$$x_{i,t}^{(k)} = \left|r_{i,t}\right|^{k}, \quad k = 1, 2, 3, 4 \tag{8}$$

where k = 1, 2, 3, and 4 correspond to absolute returns, squared returns, cubic absolute returns, and fourth-power returns, respectively. The VAR in Eq. (3) is estimated separately for each k, with $X_t = \left(x_{1,t}^{(k)}, \ldots, x_{n,t}^{(k)}\right)$ and n = 6.

For each transformation, a separate VAR(p) is estimated, with lag length p selected by AIC (maximum lag order 10); the selected lag ranges from 9 to 10 depending on the transformation (Table 4). Results using a fixed lag of 5 are directionally identical across all four transformations and are available as a robustness check. The H-step-ahead (H = 10) GFEVD is used to construct pairwise directional spillover indices. The GFEVD is row-normalized, so that each market’s decomposition of its own forecast-error variance sums to 100%: the FROM index for market i, defined as the share of that variance attributable to shocks in all other markets, is therefore bounded above by 100, whereas the TO index, defined as the sum of market i’s contribution across every other market’s decomposition, is a column sum and can legitimately exceed 100. The total spillover index (TSI) for each transformation is defined as the average fraction of forecast-error variance attributable to cross-market shocks, expressed as a percentage. Net spillovers for each market i are computed as NET = TO − FROM; because TO and FROM are each column and row aggregates of the same underlying decomposition, NET sums to zero across markets within each transformation, with positive (negative) values indicating net transmission (reception) of shocks.

Based on the normalized decomposition in Eq. (7), computed separately for each transformation k, the FROM, TO and NET spillover indices of market i are defined as:

$$\text{FROM}_{i}^{(k)}(H) = 100 \sum_{j=1, j \neq i}^{n} \tilde{\theta}_{ij}^{(k)}(H) \tag{9}$$

$$\text{TO}_{i}^{(k)}(H) = 100 \sum_{j=1, j \neq i}^{n} \tilde{\theta}_{ji}^{(k)}(H) \tag{10}$$

$$NET_{i}^{(k)}(H) = TO_{i}^{(k)}(H) - FROM_{i}^{(k)}(H) \tag{11}$$

and the total spillover index is the average of the cross-market variance shares over all markets:

$$\text{TSI}^{(k)}(H) = \frac{100}{n} \sum_{i=1}^{n} \sum_{j=1, j \neq i}^{n} \tilde{\theta}_{ij}^{(k)}(H) \tag{12}$$

Summing Eq. (11) over all markets gives $\sum_{i=1}^{n} \text{NET}_{i}^{(k)}(H) = 0$, because the sums of the TO and FROM indices across markets both equal the sum of all off-diagonal elements of the normalized decomposition matrix.

### 3.5 Estimation and Inference

All estimations are carried out in Python using standard econometric libraries. The variances are decomposed using the moving-average form of the estimated VAR system. The lag-length selection process is performed separately for each return-magnitude transformation to achieve more robust results. The results are obtained using the forecast horizon H = 10 days, which corresponds to the convention used in the literature [5]. In addition, the sensitivity analysis conducted using different horizons (H = 5 and H = 20) indicates that the directional relationships obtained in Sect. 4 are largely insensitive to the horizon used (Table A1).

# 4. Data Analysis and Interpretation

## 4.1 Descriptive Statistics

The statistics of the level series and daily log-return series of all six equity market indices are shown in Table 1. The level series show positive means and moderate standard deviations, which is characteristic of the growth of equity markets over time. However, the return series deviates largely from the normal distribution.

Table 1. *Descriptive statistics of global equity index levels and returns*

| Series | Mean | Std | Min | Max | Skewness | Excess kurtosis |
| --- | --- | --- | --- | --- | --- | --- |
| Nifty 50 Index | 15073.544 | 5935.103 | 6970.60 | 26328.55 | 0.449 | -1.204 |
| Nifty 50 Return | 0.041 | 1.010 | -13.904 | 6.415 | -1.615 | 21.053 |
| S&P 500 Index | 3796.808 | 1467.698 | 1829.08 | 7609.78 | 0.692 | -0.503 |
| S&P 500 Return | 0.051 | 1.129 | -12.765 | 9.089 | -0.701 | 16.258 |
| DAX Index | 14764.383 | 4178.583 | 8441.71 | 25420.66 | 1.122 | 0.302 |
| DAX Return | 0.025 | 1.201 | -13.055 | 10.414 | -0.567 | 10.344 |
| FTSE 100 Index | 7453.896 | 1007.497 | 4993.90 | 10910.60 | 1.049 | 1.582 |
| FTSE 100 Return | 0.016 | 0.970 | -11.512 | 8.666 | -0.938 | 13.834 |
| Nikkei 225 Index | 27943.837 | 10198.237 | 14952.02 | 72366.34 | 1.507 | 2.425 |
| Nikkei 225 Return | 0.046 | 1.343 | -13.234 | 9.737 | -0.276 | 9.020 |
| Hang Seng Index | 23927.228 | 3922.543 | 14687.02 | 33154.12 | -0.207 | -0.836 |
| Hang Seng Return | -0.004 | 1.347 | -9.879 | 8.693 | -0.030 | 3.446 |

In particular, all six-return series exhibit negative skewness, supporting the known empirical finding that downward movements in equity markets are more acute compared to upward movements. The Nifty 50 return series shows the highest level of negative skewness (-1.615), indicating that the Indian market is vulnerable to acute downward movements. On the other hand, the Hang Seng return series displays near-zero skewness (-0.030) and a negative average return (-0.004) during the period under study. The six indices, each rebased to 100 at the start of the sample, are plotted in Fig. 1.

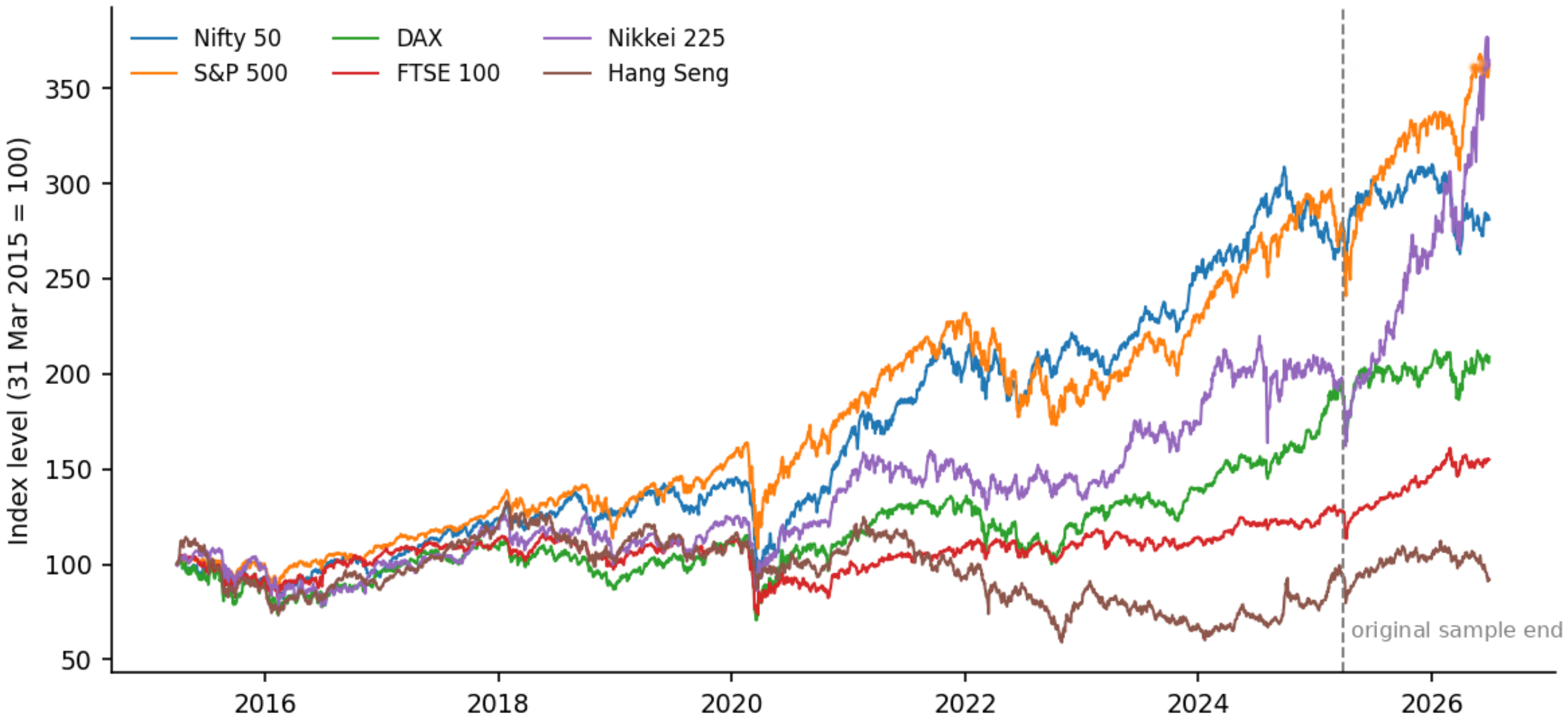

*Fig. 1 Equity index levels rebased to 100 on 31 March 2015. The dashed vertical line, labelled "prior sample end", marks the end of the original sample period (March 2025); the period to its right is the sample extension used in this study, which covers the 2025–26 boom, including the Nikkei 225's breakout above 70,000.*

Even more remarkable is that all the return series show extremely high kurtosis. Nifty 50 returns have the highest kurtosis with a 21.053 excess-kurtosis value, while the excess-kurtosis value for the S&P 500 is 16.258, for the FTSE 100 is 13.834, for the DAX is 10.344, for the Nikkei is 9.020, and for the Hang Seng is 3.446. All those values greatly exceed zero, the kurtosis of the normal distribution, indicating fat tails and an increased frequency of extreme returns. This is statistically confirmed using the Jarque–Bera test (computed over $T = 2,933$ return observations), which rejects the null hypothesis of normality in all six series at the 1% significance level, with test statistics ranging from roughly 1,450 to over 55,000. Such heavy tails imply that mean-variance risk models, and especially VaR models based on normality assumptions, will underestimate the frequency of extreme returns. These results support some of the latest approaches to modeling, in which skew-t and other fat-tailed processes are used to better represent the true characteristics of stock returns [41], and provide additional motivation for constructing portfolios based on volatility, skewness, and kurtosis [42]. The daily log-return series for the six markets are plotted in Fig. 2.

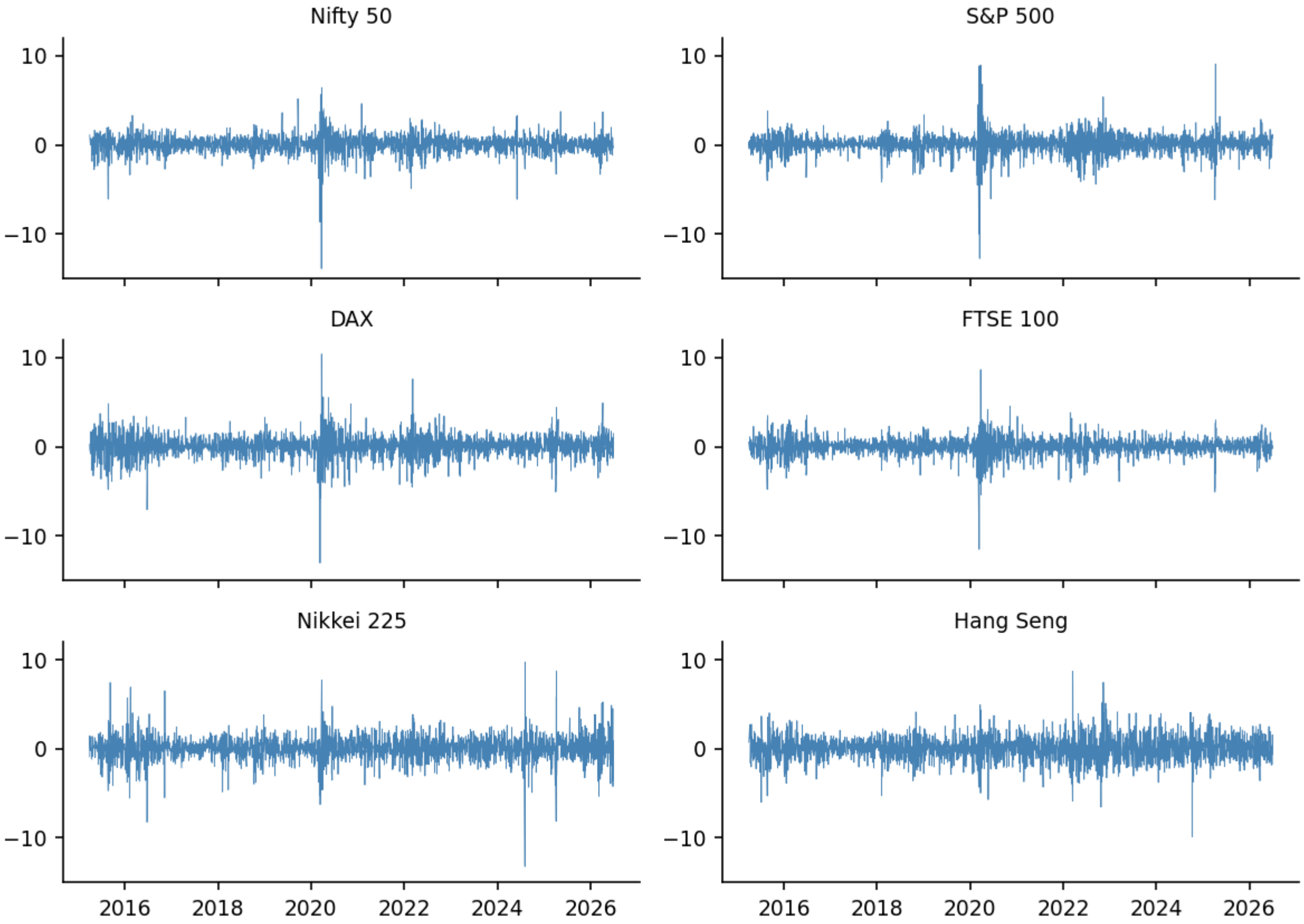

Fig. 2. *Daily log returns (%). Volatility clustering and the 2020 and 2024–26 stress episodes are visible in all six markets.*

## 4.2 Unit Root Test Results

The ADF unit root test results are shown in Table 2. The results display the pattern expected in theory. In that respect, the level series of all six equity indices do not reject the null hypothesis of a unit root (p-values varying from 0.230 in the case of the Hang Seng Index to 1.000 in the case of the Nikkei Index). This clearly indicates that the levels of the equity indices are non-stationary I(1) processes that carry a stochastic trend within them. As for the ADF values, those associated with the level series of the S&P 500, DAX, and Nikkei indices are positive. This is consistent with the pronounced upward trend in these indices during 2025–2026.

Table 2: *Augmented Dickey–Fuller unit root test results*

| Series | ADF Statistic | p-value | Lags Used |
| --- | --- | --- | --- |
| Nifty 50 Index | -0.286 | 0.928 | 0 |
| Nifty 50 Index Return | -12.133 | 0.000 | 18 |
| S&P 500 Index | 1.089 | 0.995 | 9 |
| S&P 500 Index Return | -11.225 | 0.000 | 25 |
| DAX Index | 0.615 | 0.988 | 24 |
| DAX Index Return | -19.188 | 0.000 | 7 |
| FTSE 100 Index | -0.545 | 0.883 | 0 |
| FTSE 100 Index Return | -14.895 | 0.000 | 13 |
| Nikkei 225 Index | 3.654 | 1.000 | 28 |
| Nikkei 225 Index Return | -54.669 | 0.000 | 0 |
| Hang Seng Index | -2.137 | 0.230 | 0 |
| Hang Seng Index Return | -37.661 | 0.000 | 1 |

In sharp contrast, the rejection of the null hypothesis that there is a unit root in all return series ($p = 0.000$ in all cases) indicates that the returns are an $I(0)$ stationary process. The null hypothesis of a unit root is therefore not rejected for any of the level series and is rejected for every return series. ADF test statistics in the case of return series are very large, especially in the case of the Nikkei (−54.669) and Hang Seng (−37.661). These results justify using the return series as input to the VAR-based spillovers framework.

## 4.3 Spillover Analysis Across Return-Magnitude Transformations

Directional spillovers TO, FROM, and NET indices are listed in Table 3 for each of the markets under each of the four return-magnitude transformations. The total spillover index (TSI) and selected lag lengths are reported in Table 4 for each of the four transformations.

Table 3 *Directional spillover indices (TO, FROM, NET) by market for each return-magnitude transformation*

| Series | TO | FROM | NET | Transformation |
| --- | --- | --- | --- | --- |
| Nifty 50 | 18.57 | 30.96 | -12.40 | Abs(r) |
| S&P 500 | 43.51 | 33.33 | 10.18 | Abs(r) |
| DAX | 63.19 | 46.15 | 17.04 | Abs(r) |
| FTSE 100 | 60.59 | 46.22 | 14.37 | Abs(r) |
| Nikkei 225 | 10.28 | 30.37 | -20.09 | Abs(r) |
| Hang Seng | 10.54 | 19.65 | -9.11 | Abs(r) |
| Nifty 50 | 32.26 | 67.11 | -34.85 | $r^2$ |
| S&P 500 | 58.41 | 62.46 | -4.04 | $r^2$ |
| DAX | 91.70 | 60.30 | 31.40 | $r^2$ |
| FTSE 100 | 100.42 | 59.50 | 40.92 | $r^2$ |
| Nikkei 225 | 7.63 | 26.74 | -19.12 | $r^2$ |
| Hang Seng | 5.38 | 19.68 | -14.31 | $r^2$ |
| Nifty 50 | 38.98 | 80.49 | -41.51 | $\lvert r \rvert^3$ |
| S&P 500 | 67.93 | 75.69 | -7.77 | $\lvert r \rvert^3$ |
| DAX | 96.99 | 66.98 | 30.01 | $\lvert r \rvert^3$ |
| FTSE 100 | 104.36 | 65.24 | 39.12 | $\lvert r \rvert^3$ |
| Nikkei 225 | 3.29 | 12.27 | -8.98 | $\lvert r \rvert^3$ |
| Hang Seng | 2.46 | 13.34 | -10.87 | $\lvert r \rvert^3$ |
| Nifty 50 | 50.70 | 80.51 | -29.82 | $r^4$ |

| Series | TO | FROM | NET | Transformation |
| --- | --- | --- | --- | --- |
| S&P 500 | 74.10 | 78.10 | -3.99 | $r^4$ |
| DAX | 91.58 | 71.09 | 20.49 | $r^4$ |
| FTSE 100 | 95.83 | 69.16 | 26.67 | $r^4$ |
| Nikkei 225 | 1.60 | 5.86 | -4.26 | $r^4$ |
| Hang Seng | 1.03 | 10.12 | -9.09 | $r^4$ |

Table 4. *Total spillover index and selected lag by transformation*

| Transformation | Total Spillover | Selected Lag |
| --- | --- | --- |
| Abs(r) | 34.45 | 9 |
| $r^2$ | 49.30 | 10 |
| $\lvert r\rvert^3$ | 52.33 | 10 |
| $r^4$ | 52.47 | 10 |

For absolute returns ($|r|$), the total index of spillovers amounts to 34.45%, indicating that approximately 34.45% of the forecast-error variance in absolute returns is attributable to spillovers from other markets. DAX (NET = +17.04) and FTSE 100 (NET = +14.37) are the leading net transmitters of spillovers in absolute returns, while the S&P 500 (NET = +10.18) follows them. As for the net receivers, these include the Nikkei (NET = -20.09) and Nifty 50 (NET = -12.40). The Hang Seng is likewise a net receiver (NET = -9.11). For squared returns ($r^2$), the total spillover index increases substantially to 49.30%, indicating stronger connectedness in squared-return movements across the six markets. The pattern of net transmitters and receivers observed for absolute returns largely persists for squared returns. For squared returns ($r^2$), the FTSE 100 (NET = +40.92) and DAX (NET = +31.40) are the leading net transmitters, whereas the Nifty 50 (NET = −34.85) is the leading net receiver. This pattern indicates the relevance of spillovers from European stock markets for squared return dynamics in Asian markets, particularly the Indian market. The S&P 500 index shifts from a net transmitter of spillovers in absolute returns to a net receiver of spillovers in squared returns (NET = −4.04). It means that while there is some spillover of shocks in returns from the US market to other markets, the US market receives shocks in volatility from European markets. The Nifty 50 (NET = −41.51) emerges as the largest net receiver of spillovers associated with cubic absolute returns, followed by the Hang Seng (NET = −10.87), Nikkei 225 (NET = −8.98), and S&P 500 (NET = −7.77). This suggests that large return movements in European markets are associated with sizeable spillovers to cubic absolute returns in the Indian market. This can have consequences for risk management and hedging techniques in the emerging countries. For fourth power returns ($r^4$), the total spillover index reaches 52.47%, which is broadly comparable to that observed for cubic absolute returns. The FTSE 100 (NET = +26.67) and DAX (NET = +20.49) are the dominant net transmitters of spillovers associated with fourth power returns. The Nifty 50 (NET = −29.82) remains the dominant net receiver of spillovers associated with fourth power returns, followed by the Hang Seng (NET = −9.09). There is relative balance in the spillover net of the Nikkei 225 (NET = −4.26) and S&P 500 (NET = −3.99). The net directional spillovers for each return-magnitude transformation are summarized in Fig. 3.

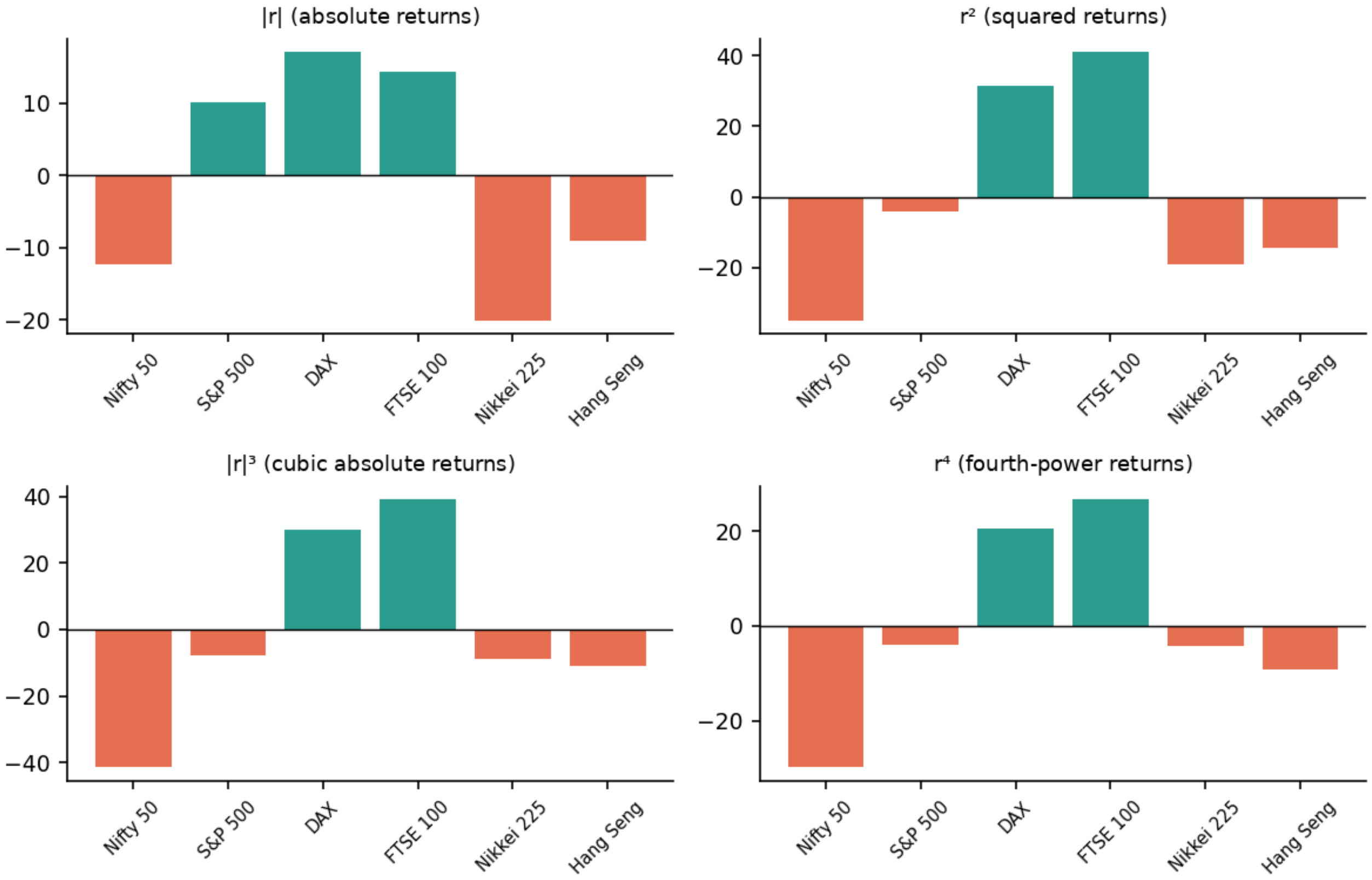

Fig. 3 *Net directional spillovers by transformation, revised sample. The green bars represent the net transmitters (DAX, FTSE 100; S&P 500 for absolute returns), while the red bars represent the net receivers (Nifty 50, Nikkei 225, Hang Seng).*

rises from 34.45% for absolute returns to 49.30% for squared returns and remains consistent through cubic absolute returns and fourth-power returns. This demonstrates increased connectedness for transformations where more weight is placed on high return magnitudes. However, these results should not be interpreted as evidence that market crashes or tail-loss events are transmitted between markets or necessarily synchronized. They illustrate the importance of examining cross-market connectedness across different return magnitudes. The rolling total connectedness index is shown in Fig. 4, and the full generalized FEVD connectedness matrices for each transformation are shown in Fig. 5.

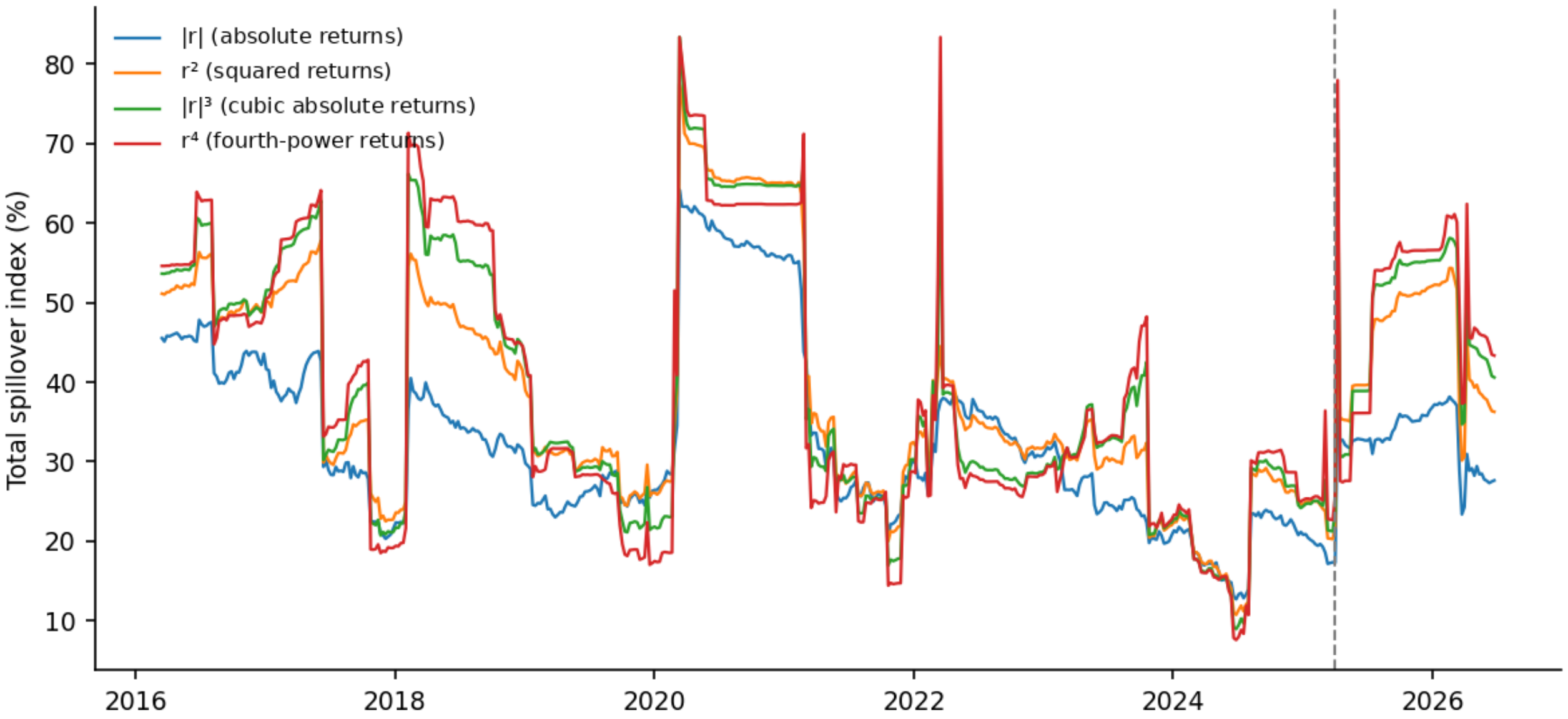

*Fig. 4 Rolling 250-day total connectedness index for the four return-magnitude transformations (VAR(2), H = 10, step of 5 days). In the legend, "1st", "2nd", "3rd" and "4th moment" denote absolute returns ($|r|$), squared returns ($r^2$), cubic absolute returns ($|r|^3$), and fourth-power returns ($r^4$), respectively; these are return-magnitude transformations and not formal statistical moments. Connectedness surges during the 2020 COVID-19 crash and again in 2025–2026. The rolling estimation uses a shorter lag length (VAR(2)) than the full-sample estimations (Table 4) because the AIC-selected lag length of 9–10 days is too long for a 250-day window. The dashed vertical line marks the end of the original sample period (March 2025); estimates to its right use data from the sample extension.*

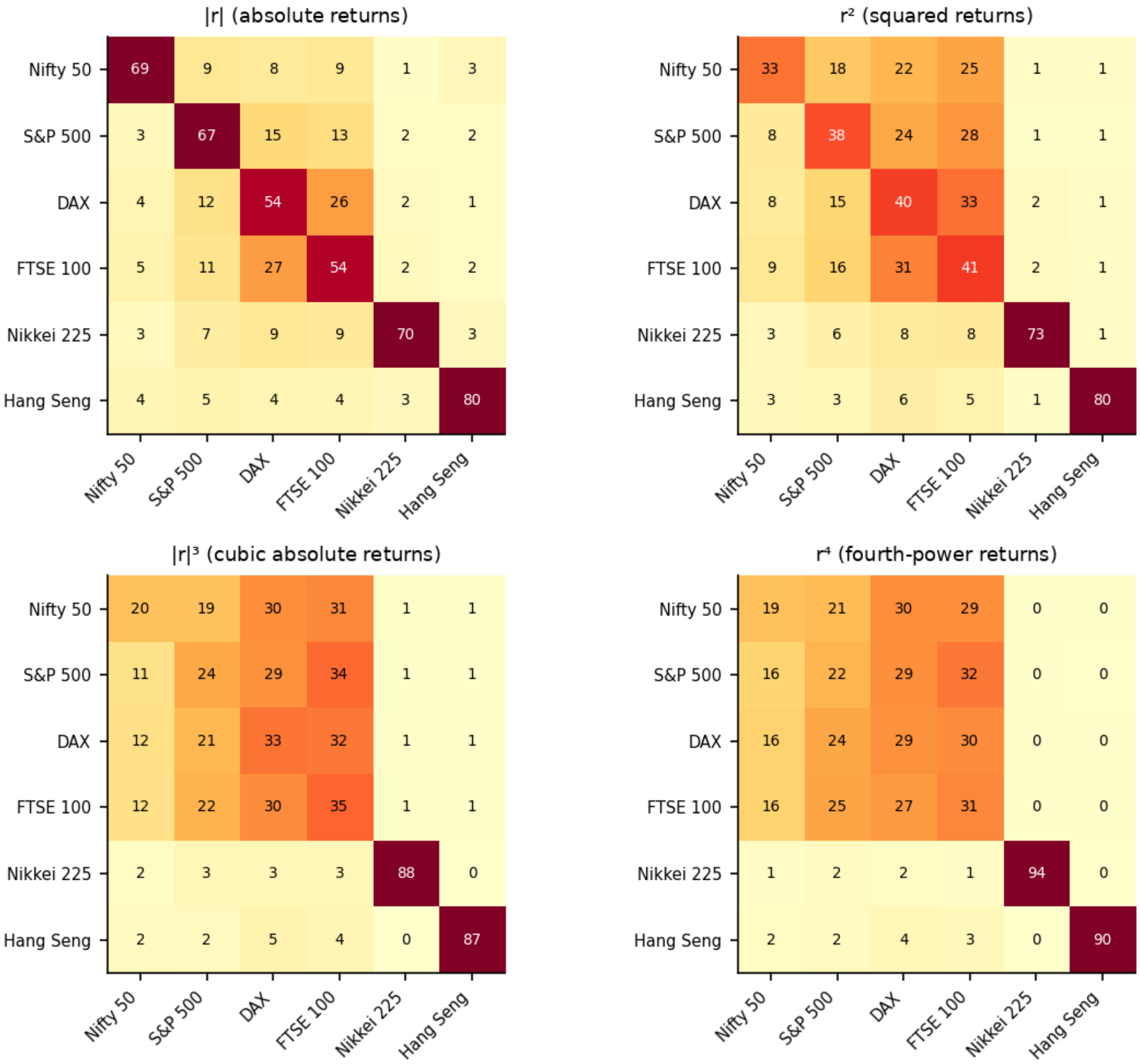

Fig. 5 *Complete generalized FEVD connectedness matrices per transformation (row = receiver, column = transmitter, entries in %). These matrices are reported in the Appendix (Table A2).*

# 5. Discussion

## 5.1 European Markets as Net Transmitters

The clearest result is that the FTSE 100 and DAX are net transmitters under all four return-magnitude transformations, and their transmitter role grows rather than fades as more weight is placed on large return movements.Spillovers of the FTSE 100 become more prominent, increasing from +14.37 in absolute return spillovers to +40.92 in squared spillovers and remaining above +26 in cubic absolute and fourth-power spillovers, while the spillovers of the DAX increase from +17.04 up to +31.40 in squared returns. In turn, the S&P 500 becomes a transmitter only of absolute return spillovers and approaches neutrality in higher-power transformations (spillovers from −7.77 to −3.99). This can be explained by two factors. First, the DAX and the FTSE 100 are deep and liquid indices used by foreign investors for hedging global risk and closed after the Asian markets, so any news during European sessions is immediately priced (Sect. 5.6). Second, being closed even later, the S&P 500 is not a persistent transmitter, and therefore, its later closure does not fully explain the transmitter status of Europe. Nevertheless, the transmitter status of Europe should be interpreted as predictive connectedness rather than economic dominance.

## 5.2 Asian Markets as Net Receivers

Under all four transformations, the Nifty 50, Nikkei 225, and Hang Seng are net receivers. The most prominent among them is the Nifty 50, as it represents the largest net receiver under squared, cubic absolute, and fourth-power transformations (NET = −34.85, −41.51, and −29.82, respectively). Two explanations provided in the literature are in accordance with the obtained findings [8,11]. First, the impact priced on the European and American markets reaches the Asian markets at their opening after taking into account the response of local investors to overnight news, which increases the fraction of forecast-error variance of Asia being explained by the Western region. Second, international institutional investment portfolios include stocks from both Europe and Asia; therefore, large movements in European indices affect the pricing of Asian assets through portfolio adjustment. It is not concluded that India is more prone to contagion from Europe due to the fact that part of the effect may be driven by different closing times (Sect. 5.6).

## 5.3 Implications for Risk Management and Portfolio Construction

Investors should note that there is a material difference in connectedness in that larger return shocks carry more weight in that total spillover goes up from 34.45% for absolute returns to 49–52% in the case of higher power transformations. Thus diversifying investments in these six markets will not help as much during price shock events compared to the risk measures which use absolute returns. Value at Risk and Expected Shortfall type risk measures can be supplemented by connectedness measures based on higher power return transformations, and data driven AI based risk monitoring tools provide one possible implementation path [43]. Since the Nifty 50 index is the most consistent net recipient, portfolios with substantial Indian stock exposure require extra attention in terms of spillovers coming from Europe, and skewness-adjusted risk parity [42], as well as tail risk hedging taking into account connectedness, require exploration.

## 5.4 Implications for Regulation and Policy

Given that the FTSE 100 and the DAX serve the function of persistent transmitters under the return magnitude transformations and more so in those scenarios where weight is put on large return magnitudes, it can be inferred that it would make sense for the European stock market to be considered during international risk assessment exercises. Macro prudential stress test may incorporate the connectedness measure under a number of return magnitude transformations along with the already existing risk measures, because otherwise, some form of connectedness may go undetected given the fact that risk measures are computed on absolute returns only. Because non-synchronous trading hours can affect the directional estimates (Sect. 5.6), these signals are best used as predictive indicators rather than as evidence of causal transmission.

## 5.5 Comparison with Prior Literature

The results both confirm and qualify earlier connectedness studies. The prominence of large developed markets as net transmitters agrees with Diebold and Yilmaz [3,4], who found the United States and the largest European economies to be the main sources of return and volatility spillovers in global equity markets. A notable difference is that the S&P 500 is close to balance under the higher-power transformations in the present sample, leaving the European markets as the more persistent transmitters. Consistent with Yarovaya et al. [44], who analysed return and volatility spillovers separately, connectedness patterns here differ across return-magnitude transformations. The surge in rolling connectedness during 2020 (Fig. 4) also matches evidence of heightened spillovers and volatility contagion among major markets during the COVID-19 pandemic [21,22]. The results diverge, however, from studies such as Díaz et al. [45] and Contessi and De Pace [39], which reported a growing net-transmitter role for Asian markets, particularly Hong Kong, during the pandemic. Two reasons may reconcile this difference. Those studies use short, crisis-specific windows centred on the early months of COVID-19, when shocks plausibly originated in and around China, whereas the current sample spans more than a decade in which the initiating shocks more often came from Western markets. In addition, daily close-to-close returns across staggered trading hours can favour later-closing markets as apparent transmitters (Sect. 5.6), an effect likely to be stronger in full-sample estimates than in studies built around a single, well-identified shock.

### 5.6 Limitations

The methodological flaw is worth pointing out. The six indices trade off at different times during the course of the global trading day. Nifty 50, Nikkei 225, and Hang Seng close several hours before the closing of the FTSE 100, DAX, and S&P 500. Since the spillover approach relies on closing-to-closing returns, any shock that arises after the close of Asian markets but before or during the European and U.S. trading period must, by definition, first be priced into European and U.S. closing levels. Same-day VAR systems of this kind therefore tend to attribute predictive content to the later-closing markets, which can inflate the apparent transmitter role of the FTSE 100, DAX, and S&P 500 and inflate the apparent receiver role of the Nifty 50, Nikkei 225, and Hang Seng, independent of any genuine difference in economic influence. A weekly-frequency robustness check, based on aggregation to a common weekly interval, produces a qualitatively similar hierarchy of transmitters and receivers to that reported in Sect. 4.3. Although weekly aggregation may reduce the influence of differences in market closing times, it does not eliminate potential timing-related biases. Therefore, the robustness results provide additional support for the observed connectedness patterns but do not fully resolve the limitations associated with non-synchronous trading hours in the daily-frequency analysis. The net volatility ($r^2$) spillovers for the original and updated samples are compared in Fig. 6.

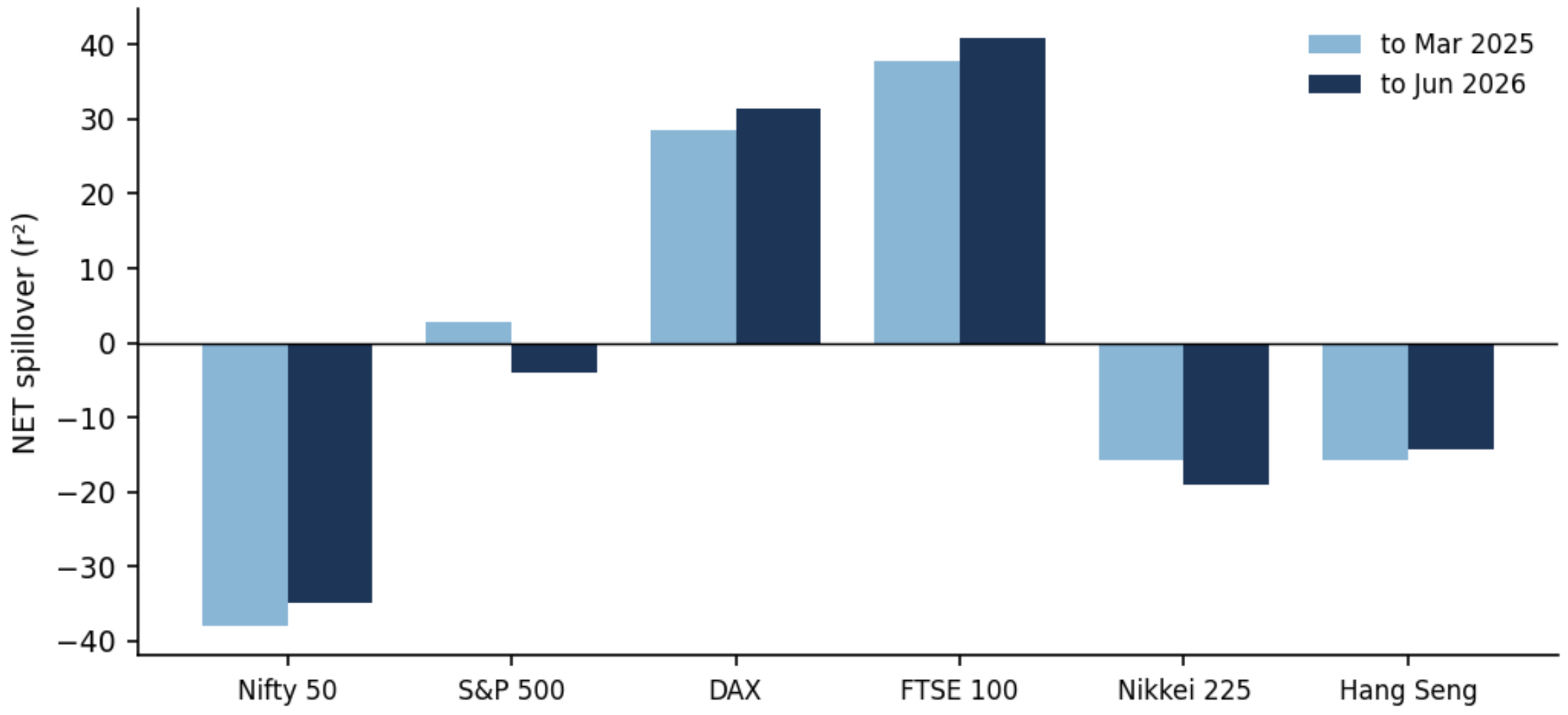

Fig. 6 *Net volatility ($r^2$) spillovers using the original and updated samples with the same estimation procedure. The comparison illustrates the sensitivity of the net connectedness estimates to the sample period, with the net-transmitter position of the FTSE 100 appearing more pronounced in the extended sample.*

Readers should note that the magnitudes of the NET estimates are subject to this qualification. Although the general measures of connectedness are quite similar across different return-size measures, the direction and magnitude of connectedness for individual markets may be partly due to the timing of market openings and the timing of information reaching those markets. Hence, it is best to consider the outcomes as predictive connectedness.

## 6. Conclusion

This study analyzes the connectedness among six major stock market indices from 31st March 2015 to 30th June 2026 using the Diebold-Yilmaz approach and four variations of return-magnitude measures: absolute returns, squared returns, cubed absolute returns, and quartic returns. To start with, there would be greater connectedness if bigger returns would have been assigned more importance since in such a case, the total spillover index would range between 49% and 52% compared to 34.45%. Second, the order of transmitters and receivers is stable under different transformations. The FTSE 100 and DAX index remain transmitters all the time, the S&P 500 shifts from being a transmitter to approaching neutrality, while the Nifty 50, Nikkei 225, and Hang Seng index stay receivers with the Nifty 50 being the biggest receiver after applying cubic absolute and fourth-order transformations. This order coincides with the literature that considers developed markets as major predictors. Three, all six-series of returns are highly non-normal, skewed negatively and with kurtosis, and all markets fail the Jarque-Bera test of normality at the 1% significance level. Transformations utilized in this case measure the magnitude sensitivity of returns and cannot be viewed as the measure of skewness and kurtosis. Overall, the above results show that when conducting risk assessment using absolute returns, there may be an underestimation of connectedness during extreme market moves, which is of great importance to investors and regulatory agencies with exposures to the Indian stock market. Since the six markets have different closing hours, the directional results imply predictive connectedness and not causal transmission.

There are numerous possibilities for future research arising from this study. First, the suggested framework of connectedness can be expanded to include financial asset categories beyond the equity market to assess whether the same pattern of connectedness holds across return-magnitude transformations. Second, time-varying parameter methods, such as TVP VAR, can explore the dynamics of the relative positioning of net transmitters and net receivers. Third, the use of high-frequency or synchronized intraday data could help address the limitations associated with non-synchronous market closing times and provide a more precise assessment of cross-market directional connectedness. Finally, integrating network-centrality measures with the connectedness framework could offer additional insights into the structure of global financial market interdependence and the relative importance of individual markets within the network [14].

## Acknowledgments

*The authors have no acknowledgments to declare.*

## Author contributions

**Ajay Chauhan:** Conceptualization, Methodology, Formal analysis, Writing – original draft; **Priya Gupta:** Conceptualization, Supervision, Project administration, Writing – original draft, Writing – review & editing; **Ishank Mishra:** Data curation, Software, Formal analysis, Visualization; **Harshita Sharma:** Literature review, Investigation; **Anirban Chakraborti:** Methodology, Validation, Writing – review & editing; **Sanjeev Gupta:** Validation, Resources, Writing – review & editing.

## Conflict of interest

*The authors declare that they have no conflicts of interest.*

## Funding

*This research received no specific grant from any funding agency.*

## Data availability

The daily closing price series for all six equity indices were retrieved from Yahoo Finance using an open-source finance Python library; the data-collection script is available at https://github.com/ishank-m/fetch-market-data. Because the underlying data are publicly available at no cost, the full sample can be reconstructed by any researcher. The estimation code used to produce the spillover results and figures is available at https://github.com/ishank-m/Higher-Order-Moment-Spillover-Analysis-in-Global-Stock-Markets.

# Appendix A

This appendix reports the following supporting results: the sensitivity of the directional spillovers to specification choices (Table A1), the full generalized forecast-error-variance-decomposition (FEVD) connectedness matrices underlying the TO/FROM/NET summaries in Table 3 (Table A2), and a comparison of net spillovers between the prior sample and the updated sample estimated with identical code.

## A.1 Robustness of net spillovers to specification choices

Table A1 reports the total spillover index (TSI) and each market’s net spillover (NET = TO − FROM) under five specifications: forecast horizons of 5, 10 (the baseline used in the main text), and 20 days; a complete-case panel retaining only common trading days rather than previous-close filling; and simple percentage returns in place of log returns. The DAX and FTSE 100 are net transmitters and the Nikkei 225 is a net receiver in all twenty combinations of variant and transformation. The Nifty 50 and the Hang Seng are net receivers in nineteen of the twenty, the exceptions arising for fourth power returns (the complete case panel for the Nifty 50 and simple returns for the Hang Seng). The S&P 500 is a net transmitter for absolute returns and a net receiver for squared and cubic absolute returns in every variant, while its sign for fourth power returns changes in two variants. The size of the Nifty 50 net receiver position is sensitive to the complete case panel, falling from −41.51 to −4.78 for cubic absolute returns. The direction of transmission reported in the main text is therefore robust for the European markets and the Nikkei 225, but less so for the Nifty 50 and the S&P 500 under the most extreme transformations.

Table A1 *Robustness of the total spillover index and net directional spillovers to forecast horizon, missing-data convention, and return definition. NET in percentage points; positive = net transmitter.*

| Variant | TSI | Nifty 50 | S&P 500 | DAX | FTSE 100 | Nikkei 225 | Hang Seng |
| --- | --- | --- | --- | --- | --- | --- | --- |
| ***Abs(r)*** | | | | | | | |
| H = 5 | 31.56 | -6.48 | +2.05 | +14.49 | +12.26 | -17.15 | -5.17 |
| H = 10 (base) | 34.45 | -12.40 | +10.18 | +17.04 | +14.37 | -20.09 | -9.11 |
| H = 20 | 36.39 | -15.69 | +15.86 | +18.27 | +15.60 | -23.24 | -10.81 |
| Complete-case | 38.74 | -15.61 | +7.76 | +19.78 | +20.09 | -20.00 | -12.03 |
| Simple returns | 33.59 | -11.94 | +10.67 | +16.13 | +13.41 | -19.46 | -8.81 |
| $r^2$ | | | | | | | |
| H = 5 | 42.79 | -10.76 | -18.54 | +20.90 | +27.72 | -13.74 | -5.58 |
| H = 10 (base) | 49.30 | -34.85 | -4.04 | +31.40 | +40.92 | -19.12 | -14.31 |

| Variant | TSI | Nifty 50 | S&P 500 | DAX | FTSE 100 | Nikkei 225 | Hang Seng |
| --- | --- | --- | --- | --- | --- | --- | --- |
| H = 20 | 51.12 | -40.47 | -1.13 | +33.03 | +46.48 | -22.11 | -15.81 |
| Complete-case | 50.59 | -14.10 | -12.07 | +26.42 | +41.09 | -24.22 | -17.12 |
| Simple returns | 48.53 | -34.04 | -2.94 | +26.58 | +40.01 | -21.02 | -8.59 |
| $\lvert r\rvert^3$ | | | | | | | |
| H = 5 | 47.80 | -19.72 | -19.94 | +21.83 | +29.48 | -4.67 | -6.99 |
| H = 10 (base) | 52.33 | -41.51 | -7.77 | +30.01 | +39.12 | -8.98 | -10.87 |
| H = 20 | 53.20 | -44.87 | -4.06 | +28.79 | +41.95 | -10.69 | -11.12 |
| Complete-case | 51.30 | -4.78 | -16.82 | +18.80 | +28.73 | -12.45 | -13.48 |
| Simple returns | 55.01 | -47.79 | -2.59 | +25.78 | +40.78 | -14.35 | -1.82 |
| $r^4$ | | | | | | | |
| H = 5 | 50.68 | -17.54 | -16.11 | +19.65 | +24.59 | -2.61 | -7.98 |
| H = 10 (base) | 52.47 | -29.82 | -3.99 | +20.49 | +26.67 | -4.26 | -9.09 |
| H = 20 | 52.93 | -32.35 | +0.36 | +18.16 | +27.82 | -4.89 | -9.10 |
| Complete-case | 51.00 | +0.14 | -17.75 | +14.33 | +20.21 | -4.36 | -12.56 |
| Simple returns | 55.45 | -54.24 | +14.89 | +17.05 | +29.38 | -8.55 | +1.47 |

## A.2 Generalized FEVD connectedness matrices

Table A2 presents the full 6×6 generalized FEVD connectedness matrix for each transformation. Entry (i, j) is the percentage of the 10-day forecast-error variance of market i (row, the receiver) explained by shocks to market j (column, the transmitter); diagonal entries are own-variance shares. Each row sums to 100. The off-diagonal column sums correspond to the TO measures, and the off-diagonal row sums to the FROM measures, reported in Table 3.

Table A2. *Generalized FEVD connectedness matrices by transformation (row = receiver, column = transmitter; entries in %). Rows sum to 100.*

**$|r|$ (absolute returns)**

| Receiver \ Transmitter | Nifty 50 | S&P 500 | DAX | FTSE 100 | Nikkei 225 | Hang Seng |
| --- | --- | --- | --- | --- | --- | --- |
| Nifty 50 | 69.04 | 9.24 | 8.23 | 9.08 | 1.36 | 3.06 |
| S&P 500 | 2.74 | 66.67 | 14.63 | 12.77 | 1.60 | 1.58 |
| DAX | 4.40 | 11.63 | 53.85 | 26.30 | 2.34 | 1.48 |
| FTSE 100 | 5.04 | 10.57 | 26.54 | 53.78 | 2.38 | 1.70 |
| Nikkei 225 | 2.53 | 7.17 | 9.35 | 8.60 | 69.63 | 2.72 |
| Hang Seng | 3.86 | 4.91 | 4.44 | 3.84 | 2.60 | 80.35 |

**$r^2$ (squared returns)**

| Receiver \ Transmitter | Nifty 50 | S&P 500 | DAX | FTSE 100 | Nikkei 225 | Hang Seng |
| --- | --- | --- | --- | --- | --- | --- |
| Nifty 50 | 32.89 | 18.09 | 21.59 | 24.91 | 1.40 | 1.12 |
| S&P 500 | 8.45 | 37.54 | 24.25 | 28.20 | 0.68 | 0.87 |
| DAX | 8.40 | 15.29 | 39.70 | 33.44 | 2.16 | 1.00 |
| FTSE 100 | 9.29 | 15.84 | 31.21 | 40.50 | 2.05 | 1.11 |
| Nikkei 225 | 3.08 | 5.75 | 8.16 | 8.48 | 73.26 | 1.27 |
| Hang Seng | 3.03 | 3.44 | 6.49 | 5.38 | 1.33 | 80.32 |

**$|r|^3$ (cubic absolute returns)**

| Receiver \ Transmitter | Nifty 50 | S&P 500 | DAX | FTSE 100 | Nikkei 225 | Hang Seng |
| --- | --- | --- | --- | --- | --- | --- |
| Nifty 50 | 19.51 | 19.03 | 29.54 | 30.65 | 0.71 | 0.57 |
| S&P 500 | 11.38 | 24.31 | 29.16 | 34.03 | 0.60 | 0.53 |
| DAX | 11.96 | 21.10 | 33.02 | 32.40 | 0.93 | 0.59 |
| FTSE 100 | 11.88 | 22.09 | 29.78 | 34.76 | 0.84 | 0.65 |
| Nikkei 225 | 1.80 | 3.46 | 3.47 | 3.42 | 87.73 | 0.12 |
| Hang Seng | 1.96 | 2.25 | 5.05 | 3.87 | 0.21 | 86.66 |

**$r^4$ (fourth power returns)**

| Receiver \ Transmitter | Nifty 50 | S&P 500 | DAX | FTSE 100 | Nikkei 225 | Hang Seng |
| --- | --- | --- | --- | --- | --- | --- |
| Nifty 50 | 19.49 | 20.85 | 29.71 | 29.34 | 0.35 | 0.27 |
| S&P 500 | 15.71 | 21.90 | 29.33 | 32.42 | 0.43 | 0.21 |
| DAX | 16.22 | 24.40 | 28.91 | 29.78 | 0.41 | 0.27 |
| FTSE 100 | 16.02 | 25.06 | 27.44 | 30.84 | 0.37 | 0.28 |
| Nikkei 225 | 1.05 | 1.90 | 1.52 | 1.39 | 94.14 | 0.00 |
| Hang Seng | 1.69 | 1.89 | 3.57 | 2.91 | 0.05 | 89.88 |